\documentclass[reqno,a4paper,11pt]{article}

\usepackage{CJK,amsmath,amsthm,dsfont,amsfonts,amssymb,fancyhdr}
\usepackage{enumerate}
\usepackage{bbm,color,soul,supertabular,longtable,verbatim,extarrows}
\usepackage{titlesec}
\usepackage{graphicx}
\usepackage{cite}
\usepackage[export]{adjustbox}
\usepackage{graphicx,multirow,bm,rotating}
\usepackage[title]{appendix} 
\usepackage{booktabs,multirow,makecell}
\usepackage{tikz}
\usepackage{verbatim}
\usepackage[noblocks]{authblk}
\usepackage{ulem}
\usepackage{cancel}
\usepackage{subfigure}
\usepackage{booktabs,multirow,makecell}
\usepackage[top=2.4cm,bottom=2.2cm,left=2.6cm,right=2cm]{geometry} 
\usepackage{hyperref}
\usepackage{authblk}
\usepackage[ruled,linesnumbered]{algorithm2e}

\newtheorem{theorem}{Theorem}
\theoremstyle{definition}

\theoremstyle{plain}

\newtheoremstyle{noparens}
  {}{}
  {\itshape}{}
  {\bfseries}{.}
  { }
  {\thmname{#1}\thmnumber{ #2}\mdseries\thmnote{ #3}}

\theoremstyle{noparens}

\title{\textbf{On the generalized $k$-independence number in trees with maximum degree at most $\Delta$}\thanks{This work was supported by Beijing Natural Science Foundation (Grant No. 1252010).}}

\author{
    Meiqin Wang, \quad  Min Xu\thanks{\hangindent=1.5em Corresponding author. \newline {\em E-mail address:} xum@bnu.edu.cn (M. Xu).}, \quad  Ning Zhang
}

\date{}
\begin{document}
\maketitle
\vspace{-2em}

\begin{center}
    \emph{School of Mathematical Sciences, Beijing Normal University,} \\
    \emph{Key Laboratory of Mathematics and Complex Systems, Ministry of Education,} \\
    \emph{Beijing, 100875, China}
\end{center}

\renewcommand\abstractname{Abstract}
\begin{abstract}
A generalized $k$-independent set in a graph $G$ is a vertex subset whose induced subgraph contains no trees of order $k$, and the generalized $k$-independence number $\alpha_k(G)$ is the cardinality of a maximum $k$-independent set in $G$. The problem of computing $\alpha_k(G)$ is NP-hard for general graphs with $k=2$ \cite{Karp}, and for bipartite graphs with $k=3$ \cite{4}. In this paper, we present a polynomial-time algorithm for finding a maximum generalized $k$-independent set in any tree $T$.
Furthermore, we also show that for $k\geq2$ and any tree $T$ of order $n$ with maximum degree at most $\Delta$ $(\Delta\geq 3)$, the generalized $k$-independence number satisfies
\[\alpha_k(T)\leq \begin{cases}
\Bigl\lceil\displaystyle\frac{(\Delta-1)(k-1)n}{(\Delta-1)(k-1)+1}\Bigr\rceil & (n\equiv 0,\,\cdots,\,k-1 \pmod{(\Delta-1)(k-1)+1}), \\
\Bigl\lfloor\displaystyle\frac{(\Delta-1)(k-1)n}{(\Delta-1)(k-1)+1}\Bigr\rfloor & (n\equiv k,\,\cdots,\, (\Delta-1)(k-1) \pmod{(\Delta-1)(k-1)+1}).
\end{cases}\]

Furthermore, we establish a necessary and sufficient condition for equality. This generalizes the results of \cite{Mohr,A,Huang}, which are restricted to $\Delta=3$ and $k=2,3,4$.

\end{abstract}

\section{Introduction}
\quad\,\, We consider simple, finite, undirected graphs throughout this paper. Let $G=(V(G),E(G))$ be a graph with a vertex set $V(G)$ and an edge set $E(G)$. For $v\in V(G)$, let $N_G(v)=\{u\in V:uv\in E\}$ and $N_G[v]=\{v\}\cup N_G(v)$. We define the degree of $v$ as $d_G(v) = |N_G(v)|$. For an integer $k\geq1$, a \textit{$k$-path} is a path of order $k$ (denoted $P_k$), and a \textit{$k$-tree} is a tree of order $k$; a subcubic tree is a tree of maximum degree at most $3$. For graphs $G_1$ and $G_2$, we denote their disjoint union by $G_1\cup G_2$ and the disjoint union with $k$ copies of $G_1$ by $k\,G_1$. The \textit{vertex-induced subgraph} of $G$ on $S\subseteq V(G)$ is $G[S]$. We follow \cite{1} for the graph-theoretical terminology and notations that are not defined here.

A subset $S\subseteq V(G)$ is an independent set if $G[S]$ has no edges$;$ the independence number $\alpha(G)$ is the cardinality of a maximum independent set of $G$. 
The Maximum Independent Set problem (MIS) involves finding a maximum independent set in a graph. This problem is  NP-hard in general \cite{Karp}. Various bounds for the independence number appear in a survey \cite{Larson}.
 We present several upper bounds on the independence number as follows: for a connected graph $G$ of order $n$ and $m$ edges and maximum degree $\Delta\geq2$,
\[\alpha(G)\leq 
\begin{cases}\displaystyle
\frac{\Delta n}{\Delta+1} &\text{\cite{Shaveisi}},\\
\displaystyle
 \Bigl\lfloor\displaystyle\frac{1}{2}+\sqrt[2]{\frac{1}{4}+n^2-n-2m}\Bigr\rfloor &\text{\cite{Hansen}}.\\ 
\end{cases}\]
In 2018, Mohr and Rautenbach \cite{Mohr} showed that the independence number of a subcubic tree of order $n$ is at most $\displaystyle\frac{2n+1}{3}$,

An independent set is equivalently a vertex set whose induced subgraph contains no $2$-trees. In 1981, Yannakakis \cite{4} introduced \textit{the dissociation set} as a vertex set whose induced subgraph has no $3$-trees. \textit{The dissociation number} $diss(G)$ of $G$ is the size of a maximum dissociation set in $G$. Yannakakis \cite{4} proved that computing $diss(G)$ is NP-complete even for bipartite graphs. 
 In 2023, Zhang et al. \cite{A} determined the upper bounds of $diss(T)\leq\displaystyle\frac{4n+2}{5}$ for a subcubic tree $T$ of order $n$.

In 2024, Li and Xu \cite{3} generalized independent sets to generalized $k$-independent sets: vertex sets $S$ such that $G[S]$ contains no $k$-trees. The generalized $k$-independence number $\alpha_k(G)$ is the size of a maximum generalized $k$-independent set in $G$.  In 2026, Huang et al. \cite{Huang} determined the upper bounds of $\alpha_4(T)\leq\displaystyle\frac{6n+3}{7}$ for a subcubic tree $T$ of order $n$.

In this paper, we present a polynomial-time algorithm for finding a maximum generalized $k$-independent set in any tree $T$. Furthermore, we establish the tight upper bound of $\alpha_k(T)$ for a tree $T$ of order $n$ with maximum degree    at most $\Delta$ for $k\geq2$. We show that the generalized $k$-independence number satisfies
\[\alpha_k(T)\leq 
\begin{cases}
\Bigl\lceil\displaystyle\frac{(\Delta-1)(k-1)n}{(\Delta-1)(k-1)+1}\Bigr\rceil, & n\equiv 0,\,\cdots,\,k-1 \pmod{(\Delta-1)(k-1)+1}, \\
\Bigl\lfloor\displaystyle\frac{(\Delta-1)(k-1)n}{(\Delta-1)(k-1)+1}\Bigr\rfloor, & n\equiv k,\,\cdots,\,(\Delta-1)(k-1) \pmod{(\Delta-1)(k-1)+1}.
\end{cases}\]

Furthermore, we characterize all extremal trees attaining the upper bound of $\alpha_k(T)$ for a tree $T$ of order $n$ with maximum degree at most $\Delta$. 

For $\Delta=3$ and $k=2$, the upper bound is
\[\small\alpha(T)\leq 
\begin{cases}
\displaystyle\frac{2n}{3} & (n\equiv 0\pmod{3}), \\
\displaystyle\frac{2n+1}{3} & (n\equiv 0\pmod{3}), \\
\displaystyle\frac{2n-1}{3} & (n\equiv 0\pmod{3}).
\end{cases}\]
which improves upon the result $\alpha(T)\leq\displaystyle\frac{2n+1}{3}$ of Mohr and Rautenbach \cite{Mohr}.
For $\Delta=3$ and $k=3$, the upper bound is
\[\small\alpha_3(T) \leq
\begin{cases}
\displaystyle\frac{4n}{5}, &  n \equiv 0 \pmod{5},\\
\displaystyle\frac{4n+1}{5}, &  n \equiv 1 \pmod{5}, \\
\displaystyle\frac{4n+2}{5}, &  n \equiv 2 \pmod{5}, \\
\displaystyle\frac{4n-2}{5}, &  n \equiv 3 \pmod{5}, \\         
\displaystyle\frac{4n-1}{5}, &  n \equiv 4 \pmod{5}.\\
\end{cases}\]
which improves upon the result $\alpha_3(T)\leq\displaystyle\frac{4n+2}{5}$ of Zhang et al. \cite{A}.
For $\Delta=3$ and $k=4$, the upper bound is
\[\small\alpha_4(T) \leq
\begin{cases}
\displaystyle\frac{6n}{7}, &  n \equiv 0 \pmod{7},\\
\displaystyle\frac{6n+1}{7}, &  n \equiv 1 \pmod{7}, \\
\displaystyle\frac{6n+2}{7}, &  n \equiv 2 \pmod{7}, \\
\displaystyle\frac{6n+3}{7}, &  n \equiv 3 \pmod{7}, \\
\displaystyle\frac{6n-3}{7}, &  n \equiv 4 \pmod{7},\\
\displaystyle\frac{6n-2}{7}, &  n \equiv 5 \pmod{7}, \\
\displaystyle\frac{6n-1}{7}, &  n \equiv 6\pmod{7}.
\end{cases}\]
which improves upon the result $\alpha_4(T)\leq\displaystyle\frac{6n+3}{7}$ of Huang et al. \cite{Huang}.

The rest of this paper is organized as follows. In Section \ref{2}, we present a polynomial-time algorithm for finding a maximum generalized $k$-independent set in any tree $T$. In Section \ref{4}, we establish the tight upper bound of $\alpha_k(T)$ for a tree $T$ of order $n$ with maximum degree at most $\Delta$ for $k\geq2$. We also characterize all extremal trees that attain the upper bound of $\alpha_k(T)$. Finally, we conclude this paper in Section \ref{6}.

\section{An algorithm for trees	}\label{2}

\quad\,\,In this section, we give a polynomial-time algorithm for finding a maximum generalized $k$-independent set in a tree $T$, see Algorithm~\ref{algorithm}.

Let  $T$  be a rooted tree with its root $r\in V(T)$. For any vertex $v \in V(T)$, an \textit{ancestor} of  $v$  is every vertex on the unique path from $r$ to $v$, excluding  $v$  itself. A vertex $u\neq v$ is called a \textit{descendant} of $v$ if $v$ is an ancestor of  $u$. The \textit{level} of  $v \in V(T)$, which is denoted as $l(v)$, is the distance between $v$ and $r$. A child of $v$ is a vertex $u$ such that $d(u,v)=1$ and $l(u)=l(v)+1$. The \textit{rooted subtree}  $T_r(v)$  of  $T$ consists of  $v$  and all its descendants (with respect to  $r$ ).

{\small\begin{algorithm}[H]\label{algorithm}
\caption{Finding a maximum generalized $k$-independent set in a tree}
\KwIn{Integer $k\geq2$ and a tree $T=(V,E)$ with $V=\{v_1,v_2,\dots,v_n\}\,$}
\KwOut{Vertex sets $\mathcal{I}$,~$\mathcal{C}$, and a residual tree $H$ with $|V(H)|<k$}
Initialize the residual tree $H \gets T$ and set $\mathcal{I} \gets \emptyset$, $\mathcal{C} \gets \emptyset$\;

Choose a leaf vertex $r\in V(T)$ as the fixed global root of the original tree $T$\;
\ForEach{$v_i\in V(T)$}{
    Find the unique path $P\langle r, v_i \rangle$ in $T$, and set $\mathrm{level}(v_i)=|V(P\langle r, v_i \rangle)|-1$\;
}

\While{$|V(H)| \ge k$}{
    \ForEach{$v\in V(H)$} {
        $V(T_r(v)) \gets \emptyset$\;
        \ForEach{$u \in V(H)$} {
            \If{$v \in P\langle r, u \rangle$} {
                $V(T_r(v)) \gets V(T_r(v)) \cup \{u\}$
            }
        }
    }

    $S \gets \emptyset$\;
    \ForEach{$v\in V(H)$} {
        \If{$|V(T_r(v))| \ge k$} {
            $S \gets S \cup \{v\}$
        }
    }

    $x \gets$ any vertex in $S$\;
    \ForEach{$v \in S$} {
        \If{$\text{level}(v) > \text{level}(x)$} {
            $x \gets v$
        }
    }

    $\mathcal{C} \gets \mathcal{C} \cup \{x\}$\;
    $V(H) \gets V(H) \setminus V(T_r(x))$\;
    Update $E(H)$ to retain only the edges induced by $V(H)$\;
}
$\mathcal{I} \gets V(T)\setminus\mathcal{C}$\;
\textbf{return} $\mathcal{I}$,~$\mathcal{C}$ and residual tree $H$
\end{algorithm}}

 This algorithm runs in polynomial time. We use Dijkstra algorithm  to compute all unique paths from the fixed root $r$ to every vertex in $O(n^2)$ time. The while loop runs in $O(n^3)$ time. Hence the overall time complexity is $O(n^3)$.

A subset  $C\subset V(G)$ is a vertex cover if every edge of $G$ has at least one endpoint in $C$. The vertex cover number $\tau(G)$ of $G$ is the cardinality of a minimum
vertex cover of $G$. Gallai~\cite{9} established the identity $\alpha(G)+\tau(G)=|V(G)|$, by showing that the complement of a maximum independent set is a minimum vertex cover. 
A subset  $S\subset V(G)$ is a generalized $k$-vertex cover of $G$ if every $k$-tree of $G$ has at least one vertex in $S$. The generalized $k$-vertex cover number $\tau_k(G)$ of $G$ is the cardinality of a minimum
generalized $k$-vertex cover of $G$.  Analogously, one can prove that the complement of any maximum generalized $k$-independent set is a minimum generalized $k$-vertex cover, and the reverse statement also holds. This yields the identity $\alpha_k(G)+\tau_k(G)=|V(G)|$~\cite{14}.

\begin{theorem}\label{mis}
Let $k\ge 2$ and $T$ be a tree of order $n\ge k$. Let $\mathcal{I}$ and $\mathcal{C}$ denote the sets returned by Algorithm~\ref{algorithm}. Then $\mathcal{I}$ is a maximum generalized $k$-independent set of $T$, and $\mathcal{C}$ is a minimum generalized $k$-vertex cover.
\end{theorem}

\begin{proof}
Let $T$ be a tree of order $n$. By Algorithm~\ref{algorithm} running,
 we successively get vertices $v_1,v_2,\dots,v_s$ and their rooted subtrees $T_r(v_1),T_r(v_2),\dots,T_r(v_s)$ from the subgraphs $T,\ T-T_r(v_1),\ \dots,\ T-T_r(v_1)-\cdots-T_r(v_{s-1}).$
The algorithm finally outputs  $\mathcal{C}=\{v_1,v_2,\dots,v_s\}$, $\mathcal{I}=V(T)\setminus\{v_1,v_2,\dots,v_s\}$, and the residual tree $H=T-T_r(v_1)-\cdots-T_r(v_s)$.

We now prove that $\mathcal{I}$ is a maximum generalized $k$-independent set of $T$.

 First, we verify that $\mathcal{I}$ is a generalized $k$-independent set of $T$.
By Algorithm~\ref{algorithm}, we have $T[\mathcal{I}]=H\cup\bigcup_{i=1}^s(T_r(v_i)-v_i) $ and $|V(H)|<k$. In fact, every component of $T_r(v_i)-v_i$ has order at most $k-1$ for $1\leq i\leq s$. Suppose for contradiction that there exists some $i\in\{1,2,\dots,s\}$ such that some component $C$ of $T_r(v_i)-v_i$ has order at least $k$. Let $x$ be the child of  $v_i$ such that its rooted subtree in $T - T_r(v_1)-\cdots-T_r(v_{i-1})$ equals $C$.
 Hence, the order of the rooted subtree of $x$ in $T - T_r(v_1)-\cdots-T_r(v_{i-1})$ is at least $k$.
 However, $l(x) = l(v_i) + 1 > l(v_i)$, which contradicts the choice of $v_i$ in the subtree $T - T_r(v_1)-\cdots-T_r(v_{i-1})$. Thus, every component of  $T_r(v_i) - v_i$  has order at most $k-1$. Therefore, $T[\mathcal{I}]$ contains no tree on $k$ vertices. That is, $\mathcal{I}$ is a generalized $k$-independent set of $T$.

Next we prove maximality. Since $|V(T_r(v_i))|\ge k$ $(1\leq i\leq s)$, every generalized $k$-independent set of $T$ contains at most $|V(T_r(v_i))|-1$ vertices of $T_r(v_i)$. Consequently, any generalized $k$-independent set has order at most $n-s$. Recall that $\mathcal{I}$ is a generalized $k$-independent set with $|\mathcal{I}|=n-s$. Hence $\mathcal{I}$ is maximum.  By the duality above, $\mathcal{C}$ is a minimum generalized $k$-vertex cover of $T$.
\end{proof}

\section{The upper bound of $\alpha_k(T)$ for trees with maximum degree at most $\Delta$}\label{4}

\quad\,\,In this section, for integers $k\ge 2$ and $\Delta\ge 3$, we establish a tight upper bound on $\alpha_k(T)$ for a tree $T$ of order $n$ with maximum degree at most $\Delta$. We also give a characterization of the corresponding extremal trees.

Let $\mathcal{T}_{\Delta,k}$ denote the set of all trees $T$ with maximum degree at most $\Delta$ satisfying two conditions:
(I) $T$ has order at least $k$;
(II) there exists a vertex $v\in V(T)$ with $d(v)\leq\Delta-1$ such that every component of $T-v$ has order at most $k-1$.
Thus, if $T\in\mathcal{T}_{\Delta,k}$, then $k\leq |V(T)|\leq (\Delta-1)(k-1)+1$.
A vertex $v$ of a tree $T\in\mathcal{T}_{\Delta,k}$ that satisfies condition (II) is called a \textit{$k$-proper vertex} of $T$.
For example, $\mathcal{T}_{3,3}=\{P_3,P_4,P_5\}$, as illustrated in Figure $\ref{fig:T_3,3}$.

\begin{figure}[htbp]
    \centering 
    \includegraphics[width=0.4\textwidth]{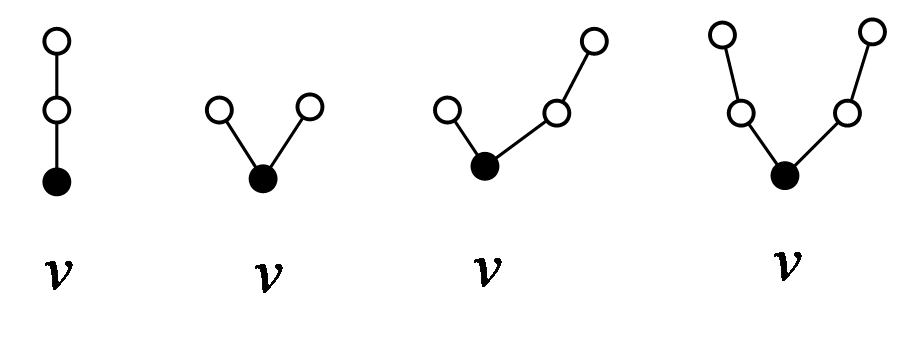}
    \caption{All possible trees $T\in\mathcal{T}_{3,\,3}$ with the $3$-proper vertex $v$.} 
    \label{fig:T_3,3} 
\end{figure}

\begin{figure}[htbp]
    \centering 
    \includegraphics[width=0.5\textwidth]{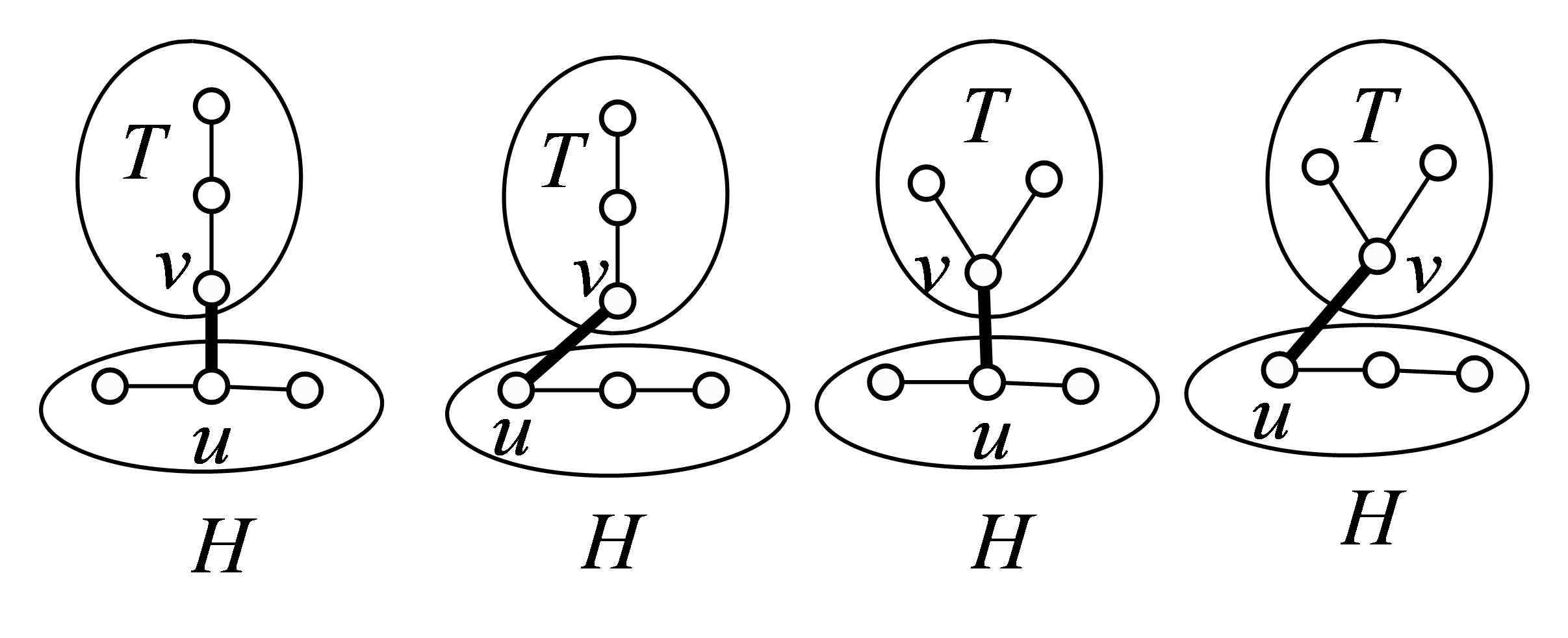}
    \caption{Illustration for all possible graphs in $H\oplus T$.} 
    \label{fig:egoplus} 
\end{figure}

Next, we construct new graph from two smaller graphs. Given a graph $H$ and a tree $T\in\mathcal{T}_{\Delta,k}$, we let $H\oplus T$ denote the family of graphs obtained by adding an edge between a $k$-proper vertex of $T$ and a vertex of $H$ with degree at most $\Delta-1$. For simplicity, we let $\varnothing\oplus T=T$ for every $T\in\mathcal{T}_{\Delta,k}$ in the rest of this paper. For example, let $H=P_3$ and $T= P_3\in\mathcal{T}_{3,\,3}$. All possible graphs contained in $H\oplus T$ are shown in Figure \ref{fig:egoplus}.

\begin{theorem}\label{sequence}
Let $k\ge2$ and $\Delta\ge3$ be integers. For any tree $T$ of order $n\geq k$ with maximum degree at most $\Delta$$,$ there exist trees $T_1,T_2,\dots,T_{\tau_k(T)}\in\mathcal{T}_{\Delta,k}$ such that $T\in H\oplus T_{\tau_k(T)}\oplus T_{\tau_k(T)-1}\oplus\cdots\oplus T_1$$,$ where $H$ is a tree of order at most $k-1$ and maximum degree at most $\Delta$.
\end{theorem}

\begin{proof}
Let $T$ be a tree of order $n\geq k$ with maximum degree at most $\Delta$. We root the original tree $T$ at a leaf $r$ and apply Algorithm~\ref{algorithm}. 
By Algorithm~\ref{algorithm} running, we iteratively select vertices $v_1,v_2,\dots,v_s$ together with their rooted subtrees $T_r(v_1),T_r(v_2),\dots,T_r(v_s)$ from the residual graphs $T,\ T-T_r(v_1),\ \dots,\ T - T_r(v_1)-\cdots-T_r(v_{s-1})$.
The algorithm outputs $\mathcal{C}=\{v_1,v_2,\dots,v_s\}$, $\mathcal{I}=V(T)\setminus\mathcal{C}$, and the residual tree $H=T - T_r(v_1)-\cdots-T_r(v_{s})$.

We claim that $T_r(v_i)\in\mathcal{T}_{\Delta,k}$ for $1\leq i\leq s$. By the choice of $v_i$, $|V(T_r(v_i))| \geq k$. If $T - T_r(v_1)-\cdots-T_r(v_{i})$ is nonempty, then $d_{T_r(v_i)}(v_i)\le\Delta-1$.
Otherwise, $T - T_r(v_1)-\cdots-T_r(v_{i})$ is empty, which implies that $v_i=r$, hence, $d_{T_r(v_i)}(v_i)=1\le\Delta-1$.
In the proof of Theorem~\ref{mis}, we showed that all the components of $T_r(v_i)-v_i$ have order at most $k-1$.
 We thus conclude that $T_r(v_i) \in \mathcal{T}_{\Delta,k}$, $v_i$ is a $k$-proper vertex of $T_r(v_i)$, and $T - T_r(v_1)-\cdots-T_r(v_{i-1}) \in [T - T_r(v_1)-\cdots-T_r(v_{i})] \oplus T_r(v_i).$
 Therefore,
\begin{align*}
 T&\in [T - T_r(v_1)] \oplus T_r(v_1)\\
&\subset [(T - T_r(v_1)-T_r(v_{2})) \oplus T_r(v_2)]\oplus T_r(v_1)\\
&\cdots\\
&\subset[T-T_r(v_1)-\cdots-T_r(v_s)]\oplus T_r(v_s)\oplus T_r(v_{s-1})\oplus\cdots\oplus T_r(v_1)\\
&=H\oplus T_r(v_s)\oplus T_r(v_{s-1})\oplus\cdots\oplus T_r(v_1).
\end{align*}
By Theorem~\ref{mis}, we conclude that $\mathcal{C}=\{v_1,v_2,\ldots,v_s\}$ is a minimum generalized $k$-vertex cover of $T$, so $s=|\mathcal{C}|=\tau_k(T)$.
\end{proof}

\begin{theorem}\label{upper!}
Let $k\geq2$ and $\Delta\geq3$ be two integers. If $T$ is a tree of order $n\geq k$ with maximum degree at most $\Delta,$ then  
\[\small\alpha_k(T)\leq f(\Delta,k)= 
\begin{cases}
\Bigl\lceil\displaystyle\frac{(\Delta-1)(k-1)n}{(\Delta-1)(k-1)+1}\Bigr\rceil & (n\equiv 0,\,\cdots,\,k-1 \pmod{(\Delta-1)(k-1)+1}), \\
\Bigl\lfloor\displaystyle\frac{(\Delta-1)(k-1)n}{(\Delta-1)(k-1)+1}\Bigr\rfloor & (n\equiv k,\,\cdots,\,(\Delta-1)(k-1) \pmod{(\Delta-1)(k-1)+1}).
\end{cases}\] 
 The equality holds if and only if for $n\equiv 0,\,\cdots,\,k-1 \pmod{(\Delta-1)(k-1)+1}$ $\big($resp. $n\equiv k,\,\cdots,\,(\Delta-1)(k-1) \pmod{(\Delta-1)(k-1)+1}\big),$ $T\in H\oplus T_{p} \oplus T_{p-1}\oplus\cdots\oplus T_{1}$ $\big($resp. $T\in H\oplus T_{p+1} \oplus T_{p}\oplus\cdots\oplus T_{1}\big),$ where $p=\Bigl\lfloor\displaystyle\frac{n}{(\Delta-1)(k-1)+1}\Bigr\rfloor$, $H$ has order at most $k-1$ with maximum degree at most $\Delta,$ and $T_i\in\mathcal{T}_{\Delta,k}$ for each $i$ such that $|V(H)|+\sum\limits_{i}|V(T_i)|=n$. 
\end{theorem}

\begin{proof}
Let $k\geq2$ and $\Delta\geq3$ be two integers. Let $n = p[(\Delta-1)(k-1)+1]+q$, where $p$ is a nonnegative integer and $0\le q\le(\Delta-1)(k-1)$. We know that $p$ and $q$ are unique. Direct computation yields 
{\small\begin{align*}
f(\Delta,k)&= 
\begin{cases}
\displaystyle\Bigl\lceil n-p-\frac{q}{(\Delta-1)(k-1)+1}\Bigr\rceil & (n\equiv 0,\,\cdots,\,k-1 \pmod{(\Delta-1)(k-1)+1}), \\
\displaystyle\Bigl\lfloor n-p-\frac{q}{(\Delta-1)(k-1)+1}\Bigr\rfloor & (n\equiv k,\,\cdots,\,(\Delta-1)(k-1) \pmod{(\Delta-1)(k-1)+1}).
\end{cases}\\
&=
\begin{cases}
n-p & (n\equiv 0,\,\cdots,\,k-1 \pmod{(\Delta-1)(k-1)+1}), \\
n-p-1 & (n\equiv k,\,\cdots,\,(\Delta-1)(k-1) \pmod{(\Delta-1)(k-1)+1}).
\end{cases}
\end{align*}}
~~~~According to Theorem \ref{sequence}, we know that there exist trees $T_1,T_2,\dots,T_{\tau_k(T)}\in\mathcal{T}_{\Delta,k}$ and $H$ such that $T\in H\oplus T_1\oplus T_2\oplus\cdots\oplus T_{\tau_k(T)}$$,$ where $H$ is a tree of order at most $k-1$ and maximum degree at most $\Delta$.
Since $T_1,T_2,\dots,T_{\tau_k(T)}\in\mathcal{T}_{\Delta,k}$, we have that $|V(T_i)|\le(\Delta-1)(k-1)+1$ for $1\le i\le\tau_k(T)$. Thus,
{\begin{align*}\label{equ3}
n&=p[(\Delta-1)(k-1)+1]+q\\
&=|V(T)|=|V(H)|+\sum_{i=1}^{\tau_k(T)}|V(T_i)|\notag\\
&\leq\tau_k(T)\cdot[(\Delta-1)(k-1)+1]+k-1.\notag
\end{align*}}
Hence,
\[\tau_k(T)\geq 
\begin{cases}
p & (n\equiv 0,\,\cdots,\,k-1 \pmod{(\Delta-1)(k-1)+1}), \\
p+1 & (n\equiv k,\,\cdots,\,(\Delta-1)(k-1) \pmod{(\Delta-1)(k-1)+1}).
\end{cases}\]

Since $\alpha_k(T)+\tau_k(T)=n$, we have
\begin{align*}
\alpha_k(T)&=n-\tau_k(T)\\
&\leq 
\begin{cases}
n-p & (n\equiv 0,\,\cdots,\,k-1 \pmod{(\Delta-1)(k-1)+1}), \\
n-p-1 & (n\equiv k,\,\cdots,\,(\Delta-1)(k-1) \pmod{(\Delta-1)(k-1)+1}).
\end{cases}\\
&=f(\Delta,k),
\end{align*}
 which establishes the upper bound.

Next, we consider the extremal trees. If $0\leq q\leq k-1$ and $\alpha_k(T)=n-p$, then $\tau_k(T)=p$. Thus, by Theorem \ref{sequence}, $T\in H\oplus T_{1} \oplus T_{2}\oplus\cdots\oplus T_{p}$. If $k\leq q\leq (\Delta-1)(k-1) $ and $\alpha_k(T)=n-p-1$, then $\tau_k(T)=p+1$. Thus, according to Theorem \ref{sequence}, $T\in H\oplus T_{1} \oplus T_{2}\oplus\cdots\oplus T_{p+1}$.

Conversely, for an arbitrary $T\in H\oplus T_{1} \oplus T_{2}\oplus\cdots\oplus T_{s}$, where $s=p$ or $p+1$, $H$ is a tree of order at most $k-1$ and maximum degree at most $\Delta$, and $T_1,T_2,\dots,T_{s}\in\mathcal{T}_{\Delta,k}$. Suppose that the operation $\oplus$ is joined by the $k$-proper vertices $\{v_1,v_2,\ldots,v_s\}$.
Hence, based on the proof of Theorem \ref{mis}, the set $\{v_1,\,v_2,\,\cdots,\,v_{s}\}$ is a minimum generalized $k$-vertex cover of $T$, which means that $\tau_k(T)=s$. Therefore, this completes the proof.
\end{proof}

\section{Conclusion and remark}\label{6}

\quad\,\,In this work,  we present a polynomial-time algorithm for finding a maximum generalized $k$-independent set in any tree $T$. Furthermore, we also establish tight upper bounds on $\alpha_k(T)$ for any tree $T$ of order $n$ with maximum degree at most $\Delta$. Regarding the upper bound of $\alpha_k(T)$, we provide a necessary and sufficient condition for all extremal trees that attain the upper bounds of $\alpha_k(T)$.


\begin{thebibliography}{99}

\bibitem{1} J. A. Bondy, U. S. R. Murty, Graph theory, Springer, New York, 2008.

\bibitem{9} T. Gallai, \"{U}ber extreme Punkt- und Kantenmengen, \textit{Ann. Univ. Sci. Budapest. E\"{o}tv\"{o}s Sect. Math.}, 2 (1959) 133--138.

\bibitem{Hansen} P. Hansen, M. L. Zheng, Sharp bounds on the order, size, and stability number of graphs, \textit{Networks}, 23 (1993) 99--102.

\bibitem{Huang} J. Huang, X.Z. Liao, L.F. Zhao, Maximum generalized 4-independent sets in subcubic trees, {\em Comput. Appl. Math.}, 45 (2026) 245.

\bibitem{Karp} R. M. Karp, Reducibility among combinatorial problems, \textit{Complex. Comput. Comput.}, (1972) 85-103.

\bibitem{14} D. K\"{o}nig, Graphs and matrices, \textit{Mat. Fiz. Lapok}, 38 (1931) 116--119.

\bibitem{Larson} C. E. Larson, The independence number project : $\alpha$-bounds, in: https://independencenumber.
wordpress.com/dynamic-surveys/.

\bibitem{3} P. S. Li, M. Xu, The maximum number of maximum generalized $4$-independent sets in trees, \textit{J. Graph Theory}, 2 (2024) 359--380.

\bibitem{Mohr} E. Mohr, D. Rautenbach, On the maximum number of maximum independent sets, \textit{Graphs Combin.}, 34 (2018) 1729--1740.

\bibitem{Shaveisi} F. Shaveisi, Lower Bounds on the Vertex Cover Number and Energy of Graphs, {\em MATCH Commun. Math. Comput. Chem.}, 87 (2022) 683--692.

\bibitem{4} M. Yannakakis, Node-deletion problems on bipartite graphs, \textit{SIAM J. Comput.}, 10 (1981) 310--327.

\bibitem{A} L. Zhang,~J. H. Tu, C. L. Xin, Maximum dissociation sets in subcubic trees, \textit{J. Comb. Optim.,} 46 (2023) paper No. 8, 13.





\end{thebibliography}
\end{document}